\documentclass[aps,prl,reprint,superscriptaddress,amsmath,amssymb]{revtex4-2}

\usepackage{graphicx}
\usepackage{dcolumn}
\usepackage{bm}
\usepackage{booktabs}
\usepackage{xcolor}
\newcommand{\rev}[1]{#1}
\usepackage[hidelinks]{hyperref}
\makeatletter
\let\inputtablerows\@@input
\AtBeginDocument{\let\frontmatter@footnote@produce\frontmatter@footnote@produce@footnote}
\makeatother

\newcommand{\F}{\mathbb{F}_2}
\newcommand{\ov}[1]{\overline{#1}}

\begin{document}
\edef\savedtextfloatsep{\the\textfloatsep}
\edef\savedfloatsep{\the\floatsep}
\edef\savedabovecaptionskip{\the\abovecaptionskip}
\edef\savedbelowcaptionskip{\the\belowcaptionskip}
\setlength{\textfloatsep}{8pt plus 1pt minus 1pt}
\setlength{\floatsep}{6pt plus 1pt minus 1pt}
\setlength{\abovecaptionskip}{4pt}
\setlength{\belowcaptionskip}{0pt}

\title{Tile Codes on Semi-Hyperbolic Tiles: High-Rate Quantum Codes on Fine-Grained Hyperbolic Lattices}

\author{Keming He}
\affiliation{Thrust of Artificial Intelligence, Information Hub,\\ The Hong Kong University of Science and Technology (Guangzhou), Guangdong 511453, China.}
\affiliation{QudeLeap Research, Shanghai 200030, China.}

\author{Xin Wang}
\email[]{felixxinwang@hkust-gz.edu.cn}
\affiliation{Thrust of Artificial Intelligence, Information Hub,\\ The Hong Kong University of Science and Technology (Guangzhou), Guangdong 511453, China.}

\date{\today}

\begin{abstract}
A central challenge in quantum error correction is to achieve both high encoding rates and large code distances under the connectivity constraints of quantum hardware. We introduce \emph{semi-hyperbolic tile codes} by placing repeated stabilizer patterns on fine-grained hyperbolic tessellations while retaining the data qubits and stabilizer positions of the corresponding surface codes. We develop a polynomial representation for stabilizer supports on semi-hyperbolic lattices. This representation uses local rotations to distinguish the edges incident on higher-degree vertices and the symmetries of the tessellation to locate data qubits in different quadrilaterals. Using stabilizer generators of weight at most eight, we obtain both a higher encoding rate and a greater distance than the corresponding surface code on each of the 14 finite lattices studied. With higher-weight stabilizer generators, we obtain a $[[900,654,4]]$ code and a $[[300,56,18]]$ code, achieving improvements by factors of $81.75$ in encoding rate and $45.36$ in $kd^2/n$, respectively, over the corresponding semi-hyperbolic surface codes. By treating lattice geometry and stabilizer patterns as separate design choices, our construction provides a common framework for studying encoding rate and connectivity requirements. This framework could also guide the co-design of high-rate quantum codes and modular hardware.
\end{abstract}

\maketitle

% ============================================================================
% Section I: Introduction
% ============================================================================
Quantum error correction (QEC) is essential for scalable fault-tolerant quantum computation, protecting logical information against physical hardware noise. Rapid experimental progress across superconducting circuits, trapped ions, and neutral-atom arrays has recently demonstrated key milestones toward fault tolerance, including tests of quantum memories and the implementation of logical operations~\cite{krinner2022,postler2022,google2023,sivak2023,bluvstein2024,google2025,bluvstein2026,lin2026surfaceoperations}.

The planar surface code is well suited to current processors because its stabilizers can be measured using only nearest-neighbor gates on a square grid~\cite{bravyi1998boundary,dennis2002memory,fowler2012}. The number of physical qubits required to protect one logical qubit to distance $d$, however, grows as $d^2$. On a closed orientable surface of genus $g$, the surface code encodes $2g$ logical qubits. Hyperbolic tessellations allow $g$ to grow linearly with the number $n$ of data qubits, giving a nonzero asymptotic encoding rate~\cite{zemor2009cayley,delfosse2013tradeoffs,breuckmann2016}. Semi-hyperbolic surface codes subdivide each face into a Euclidean grid~\cite{breuckmann2017}, a geometry suited to planar modules connected along their boundaries~\cite{higgott2026}. At fixed genus, finer subdivision can increase the distance but reduces the encoding rate $2g/n$.

Across these different lattice geometries, the standard stabilizer generators of the surface code retain the same geometric structure. Each generator acts on the data qubits along the edges incident on a single vertex or forming the boundary of a single face. A complementary approach to constructing high-rate quantum LDPC codes~\cite{tillich2014positive,panteleev2022,leverrier2022tanner,kasai2026a,bhardwaj2026,lee2026design} is to keep the lattice fixed and vary the stabilizer supports. On a periodic square lattice, bivariate bicycle (BB) codes allow stabilizers to act on qubits beyond the nearest neighbors while preserving translational symmetry~\cite{bravyi2024}. Generalized toric codes extend this construction to twisted tori, providing additional freedom in the choice of periodic boundary conditions~\cite{liang2025twisted,liang2026higher}. On planar lattices with open boundaries, tile codes have achieved higher values of $kd^2/n$ than the rotated surface code~\cite{liang2025planar,steffan2025}. Can we improve both the encoding rate and the distance of a semi-hyperbolic surface code by changing its stabilizer supports while retaining the underlying lattice?

We introduce \emph{semi-hyperbolic tile codes} by generalizing planar tile codes to fine-grained hyperbolic tessellations. We vary the stabilizer supports while retaining the data qubits and stabilizer positions of the surface code. To describe these supports, we extend the Laurent-polynomial representation on square lattices to include local rotations and the symmetries of the tessellation. Using stabilizer generators of weight at most eight, we improve both the encoding rate and the distance over the corresponding surface code on all 14 finite lattices studied. With higher-weight generators, separate examples improve the encoding rate by a factor of $81.75$ and $kd^2/n$ by a factor of $45.36$. We further show that the choice of tiles can affect which module erasures are correctable. These results could guide the co-design of high-rate quantum codes and modular hardware.

\begin{figure}[t]
  \centering
  \includegraphics[width=0.90\columnwidth]{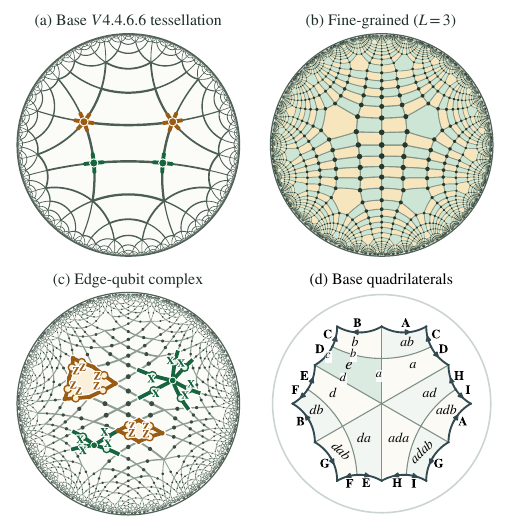}
  \caption{\label{fig:prelim}
  Construction of a semi-hyperbolic surface code on $V\,4.4.6.6$.
  (a) Vertices of degree $4$ (green) and $6$ (ochre).
  (b) Dual tessellation at $L=3$ with $X$ (green) and $Z$ (ochre) faces.
  (c) Weight-$4$ and weight-$6$ stabilizers in the equivalent cell complex. Dots in (b) and (c) mark data qubits.
  (d) Fundamental domain with 12 quadrilaterals labeled by $m\in G$. The sides of $e$ are marked $a,b,c,d$. Boundary edges with matching labels $A$--$I$ are identified in the directions indicated by the arrows.}
\end{figure}

% ============================================================================
% Section II: Preliminaries
% ============================================================================
\emph{Preliminaries.} We start from a quadrilateral tessellation of the hyperbolic plane $\mathbb{H}^2$. The face configuration $V\,2r.2s.2t.2u$ gives the vertex degrees of each quadrilateral in cyclic order. We use \emph{tessellation} for the geometric tiling and \emph{tile} for a stabilizer pattern. We fine-grain each quadrilateral into an $L\times L$ Euclidean square grid~\cite{breuckmann2017}. In the two-colorable dual tessellation of Fig.~\ref{fig:prelim}(b), data qubits occupy vertices and the two face colors distinguish $X$ and $Z$ stabilizers~\cite{higgott2026}. A degree-$q$ grid vertex gives a stabilizer acting on the $q$ qubits around the corresponding dual face. All vertices introduced by fine-graining have degree four. For each data qubit, we join the centers of the two incident $X$ faces. This places the qubit on an edge of the cell complex in Fig.~\ref{fig:prelim}(c), where $X$ and $Z$ stabilizers are associated with vertices and faces, respectively.

To define a finite code, we identify points of the hyperbolic plane $\mathbb{H}^2$ under a finite-index, torsion-free, orientation-preserving normal subgroup $\Gamma_i$ of the quadrilateral group $\square(r,s,t,u)$~\cite{higgott2026}. This gives the closed orientable quotient $\Sigma=\mathbb{H}^2/\Gamma_i$. The finite symmetry group $G=\square(r,s,t,u)_i=\square(r,s,t,u)/\Gamma_i$ acts on the resulting tessellation. Each base quadrilateral is labeled by one element $m\in G$ and contains $L^2$ data qubits, giving $n=|G|L^2$. If $\Sigma$ has genus $g$, the semi-hyperbolic surface code encodes $k=2g$ logical qubits and serves as our baseline on the same data qubits. Figure~\ref{fig:prelim} illustrates the construction on the $V\,4.4.6.6$ tessellation.

On a Euclidean square lattice, planar tile codes repeat local $X$ and $Z$ stabilizer patterns, called \emph{tiles}, over a \emph{layout} specifying the data qubits and stabilizer positions~\cite{steffan2025}. On a rectangular torus, BB codes use a pair of dual tiles specified by Laurent polynomials~\cite{bravyi2024,liang2025twisted}. Their stabilizers commute under all relative translations, giving $H_XH_Z^{\mathsf T}=0$. Further details are given in Appendix~\ref{app:prelim}.

\begin{figure}[t]
  \centering
  \includegraphics[width=0.90\columnwidth]{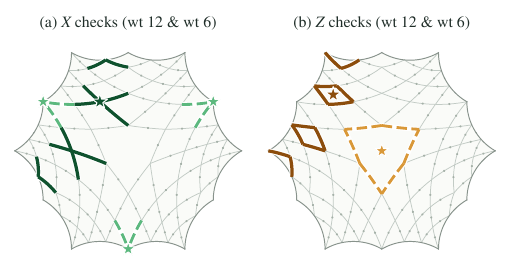}
  \caption{\label{fig:tiles}
  Representative $X$ (a) and $Z$ (b) stabilizers of the $[[108,58,4]]$ tile code on $V\,4.4.6.6$ with $\square(2,2,3,3)_{10}$ and $L=3$.
  Solid and dashed edges show the supports of weight-$12$ and weight-$6$ stabilizers, respectively. Stars mark stabilizer positions. In (a), the three light-green stars coincide after the boundary identifications in Fig.~\ref{fig:prelim}(d).}
\end{figure}

% ============================================================================
% Section III: Tile codes on semi-hyperbolic lattices
% ============================================================================
\emph{Tile codes on semi-hyperbolic lattices.} Starting from the edge-qubit cell complex of a semi-hyperbolic surface code, we construct a semi-hyperbolic tile code on the same data qubits and stabilizer positions, preserving the Pauli type at every vertex and face. Each tile specifies a pattern of edges relative to a stabilizer position and thereby determines which data qubits support the stabilizer. The stabilizer position serves as a reference for placing the tile. The selected edges need not belong to the support of the original surface-code stabilizer. The different vertex degrees of the fine-grained tessellation give rise to surface-code stabilizers of different weights. This motivates the use of multiple tiles for each Pauli type. We further allow different tiles at positions where the original stabilizers have the same Pauli type and weight. In our constructions, we seek to reuse geometric patterns across stabilizer positions and keep the number of distinct replacement rules small. The placement rule specifies which tile to use at each position and how to orient it. Both choices can depend on the base quadrilateral $m$ and the grid coordinates $(i,j)$ within it. Different stabilizer positions may give rise to the same stabilizer support. Figures~\ref{fig:prelim}(c) and~\ref{fig:tiles} illustrate this construction for the $[[108,58,4]]$ semi-hyperbolic tile code on $V\,4.4.6.6$. Every weight-$4$ stabilizer of the surface code is replaced by a weight-$12$ stabilizer of the same Pauli type. At the degree-$6$ vertices of the base tessellation, the original weight-$6$ stabilizers are retained.

When a stabilizer position is shared by several base quadrilaterals, the placement rule selects one of them as the starting quadrilateral $m$. Within this quadrilateral, the grid coordinates $(i,j)$ specify the reference position of the tile. The tile is then placed at $[m,i,j]$ with the prescribed local orientation. If the tile extends beyond the starting quadrilateral, its pattern continues across the adjoining quadrilaterals according to the side identifications. At the boundary of the fundamental domain in Fig.~\ref{fig:prelim}(d), the pattern continues from the paired side marked with the same letter. The placement rule must be compatible with the periodic boundary conditions defined by $\Gamma_i$. Whenever an element of $\Gamma_i$ maps one stabilizer position to another, it must also map the entire pattern of selected edges at the first position to that at the second. After the periodic identifications, a data qubit belongs to the stabilizer support if and only if an odd number of selected edges map to it. The supports of the $X$ and $Z$ stabilizers form the rows of the binary parity-check matrices $H_X$ and $H_Z$, respectively. These matrices define a CSS code if and only if every $X$ stabilizer overlaps every $Z$ stabilizer on an even number of data qubits. We then compute the number of logical qubits $k$ and the code distance $d$ from $H_X$ and $H_Z$.

% ============================================================================
% Section IV: Polynomial representation on semi-hyperbolic lattices
% ============================================================================
\emph{Polynomial representation on semi-hyperbolic lattices.} On a Euclidean square lattice, a pair of Laurent polynomials specifies the horizontal and vertical edges supporting a stabilizer. Multiplication by $x$ or $y$ translates the stabilizer by one lattice spacing along the corresponding axis. On a semi-hyperbolic lattice, these two translations alone cannot describe the neighborhoods of vertices where more than four squares meet. We therefore combine translations within each base quadrilateral with the symmetries of the tessellation to locate target positions, then use local rotations to select edges. The starting position $[m,i,j]$ specifies a base quadrilateral $m\in G$ and grid coordinates $0\le i,j\le L$. The group factor $g_w$ maps $m$ to $mw$ for $w\in G$. Since the edges of the cell complex run along the diagonals of the elementary squares, $x$ and $y$ shift $(i,j)$ by $(1,1)$ and $(-1,1)$, respectively. The position factor $g_w x^u y^v$ therefore maps $[m,i,j]$ to $[mw,i+u-v,j+u+v]$, preserving the parity of $i+j$ and hence the Pauli type. Let $\mathcal E$ denote the set of undirected edges and $\vec{\mathcal E}$ the set obtained by assigning both orientations to each edge. At each target position, we choose a reference oriented edge $\eta\in\vec{\mathcal E}$. For an $X$ stabilizer, $\eta$ points away from the target vertex. For a $Z$ stabilizer, we orient $\eta$ so that the target face lies to its left. The operator $\ell$ reverses $\eta$ ($\ell^2=1$), while $r$ rotates it counterclockwise about its starting vertex to the next outgoing edge. Their composition $f=r^{-1}\ell$ advances one step along the boundary of the face to the left of $\eta$~\cite{sarkar2024}. Products of $r$ and $\ell$ define oriented-edge operators $W_\nu(r,\ell)$. We represent each $w\in G$ by a monomial $g_w$ in the group algebra~\cite{lin2024}. Combining the position factors with the oriented-edge operators gives the polynomial
\begin{equation}
  P(g, x, y, r, \ell) = \sum_{\mu, \nu} c_{\mu\nu}\, g_{w_\mu} x^{u_\mu} y^{v_\mu} W_\nu(r, \ell).
  \label{eq:main-placed-poly}
\end{equation}
Here $c_{\mu\nu}\in\F$, and $\mu$ and $\nu$ label the target positions and oriented-edge operators, respectively. To evaluate each term, we first use $g_{w_\mu}x^{u_\mu}y^{v_\mu}$ to locate the target position $a_\mu$. We then apply the operators in $W_\nu(r,\ell)$ from right to left to the reference edge $\eta_{a_\mu}$ at that position. Since each data qubit lies on an undirected edge, we use the $\F$-linear projection $\pi : \F[\vec{\mathcal E}]\to\F[\mathcal E]$~\cite{leslie2014,sarvepalli2014} to map both orientations to the same undirected edge. Contributions to the same edge cancel in pairs regardless of orientation. The stabilizer support is therefore
\begin{equation}
  \operatorname{supp} S = \pi\bigl(P(g, x, y, r, \ell)\,\eta\bigr) \in \F[\mathcal{E}].
  \label{eq:oriented-tile}
\end{equation}

\begin{figure}[t]
  \centering
  \includegraphics[width=\columnwidth]{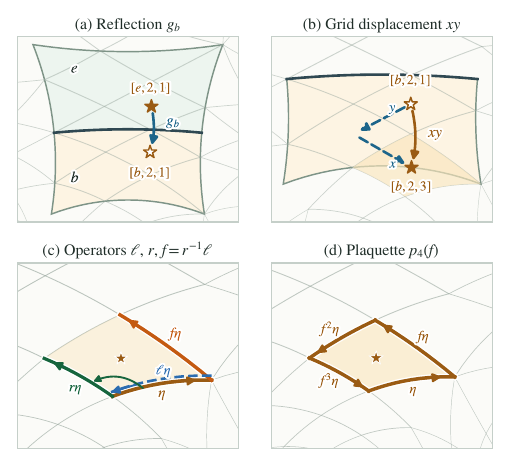}
  \caption{\label{fig:poly}
  Evaluation of the term $g_bxy\,p_4(f)$ in the weight-$12$ $Z$ stabilizer of Fig.~\ref{fig:tiles}(b).
  (a) $g_b$ maps $[e,2,1]$ across side $b$ to $[b,2,1]$.
  (b) The dashed arrows show the $y$ and $x$ steps to $[b,2,3]$. The solid arrow shows their combined displacement.
  (c) The dashed arrow shows the reversed edge $\ell\eta$. The edges $r\eta$ and $f\eta$ start at the tail and head of $\eta$, respectively.
  (d) The four terms of $p_4(f)=1+f+f^2+f^3$ select the four boundary edges of the target plaquette.}
\end{figure}

With $p_q(u) = 1 + u + \cdots + u^{q-1}$, the polynomial $p_q(r)$ collects the star of edges around a degree-$q$ vertex and $p_q(f)$ collects the boundary of a $q$-sided plaquette. On a Euclidean square lattice, translations alone suffice to specify all stabilizer positions. The polynomials $p_4(r)$ and $p_4(f)$ describe the local stabilizer generators of the Kitaev toric code. The same operators describe more general patterns in planar tile codes and generalized toric codes~\cite{steffan2025,liang2025twisted}. The weight-$12$ $Z$ stabilizer in Fig.~\ref{fig:tiles}(b) is represented by $P_{[e,2,1]}=(1+g_d+g_bxy)\,p_4(f)$. The terms $1$, $g_d$, and $g_bxy$ locate three plaquettes, and $p_4(f)$ selects the four boundary edges of each. Figure~\ref{fig:poly} illustrates how $g_bxy\,p_4(f)$ selects the four edges surrounding the plaquette at $[b,2,3]$. The $[[108,58,4]]$ code admits an $X$--$Z$ duality. A left--right reflection within each base quadrilateral maps the support of each $X$ stabilizer to that of a $Z$ stabilizer. For the weight-12 stabilizers in Fig.~\ref{fig:tiles}, this reflection leaves the position factor $1+g_d+g_bxy$ unchanged and replaces $p_4(r)$ with $p_4(f)$. If the placement rule admits no $X$--$Z$ duality, the two stabilizer polynomials are specified independently. Further details are given in Appendix~\ref{app:htc}.

% ============================================================================
% Section V: Examples of semi-hyperbolic tile codes
% ============================================================================
\emph{Examples of semi-hyperbolic tile codes.} We searched for semi-hyperbolic tile codes on three hyperbolic tessellations, $V\,4.4.6.6$, $V\,4.6.4.6$, and $V\,4.8.4.8$. We considered seven choices of finite symmetry group across these tessellations, each at $L=3$ and $5$. Table~\ref{tab:codes} compares selected examples with the corresponding semi-hyperbolic surface codes and lists the maximum stabilizer generator weight $w_{\max}$ of each tile code. We fix the positions of the data qubits and stabilizers and the module partition. The physical connectivity and circuit resources required for syndrome measurements may differ between codes. Some tile codes decompose into independent components, including copies of generalized bicycle codes. With $w_{\max}\leq 8$, the single-component codes in Tables~\ref{tab:codes4466}--\ref{tab:codes4848} improve both $k$ and $d$ over the corresponding surface codes on two of the 14 lattices. On the other 12 lattices, the examples achieving both improvements under this weight limit have multiple components. We used \textsc{QEDist}~\cite{qedist} to verify the exact distances $d=\min(d_X,d_Z)$ of the tile codes. Further details are given in Appendix~\ref{app:catalogue}.

\begin{table}[t]
\caption{\label{tab:codes}Semi-hyperbolic surface and tile codes on the same data qubits. Here $w_{\max}$ denotes the maximum stabilizer generator weight. The superscript $\star$ denotes a single component. For codes with multiple components, exactly one ($\dagger$) or at least two ($\ddagger$) encode logical qubits.}
\centering
\setlength{\tabcolsep}{1.5pt}\fontsize{8}{10}\selectfont
\renewcommand{\arraystretch}{0.96}
\begin{tabular*}{\columnwidth}{@{\extracolsep{\fill}}lcllrr@{}}
\toprule
 & & Surface code & \multicolumn{3}{c}{Tile code} \\
\cmidrule(lr){3-3}\cmidrule(l){4-6}
Symmetry Group & $L$ & $[[n,k,d]]$ & $[[n,k,d]]$ & $w_{\max}$ & $kd^2/n$ \\
\midrule
\inputtablerows{tables/main_table_rows.tex}
\bottomrule
\end{tabular*}
\end{table}

\begin{figure}[tb]
  \centering
  \includegraphics[width=0.90\columnwidth]{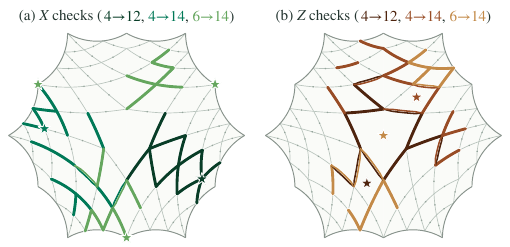}
  \caption{\label{fig:example108}Representative $X$ (a) and $Z$ (b) stabilizers of the $[[108,54,6]]$ tile code on $V\,4.4.6.6$ with $\square(2,2,3,3)_{10}$ and $L=3$. Here and in Fig.~\ref{fig:example300k14}, $q\to w$ gives the stabilizer weights in the surface code and tile code, respectively. Each color marks one stabilizer and its position (star). Two colors on one edge indicate a shared data qubit. In both figures, the three light-green stars in (a) mark a single position under the boundary identifications.}
\end{figure}

On the $V\,4.4.6.6$ lattice with symmetry group $\square(2,2,3,3)_{10}$ and $L=3$, the semi-hyperbolic surface code has parameters $[[108,4,6]]$. At the same distance, the $[[108,54,6]]$ tile code in Fig.~\ref{fig:example108} increases the number of logical qubits from 4 to 54, achieving an encoding rate of $50\%$. The corresponding value of $kd^2/n$ increases from $1.33$ to $18.00$. Compared with the $[[108,58,4]]$ code in Fig.~\ref{fig:tiles}, this code increases the distance from 4 to 6 at the cost of four logical qubits. For both Pauli types, each weight-4 stabilizer of the surface code is replaced by a stabilizer of weight 12 or 14 depending on its position, while every weight-6 stabilizer is replaced by one of weight 14. On the same lattice, the $[[108,20,12]]$ tile code encodes five times as many logical qubits as the surface code and doubles its distance.

\begin{figure}[tb]
  \centering
  \includegraphics[width=0.90\columnwidth]{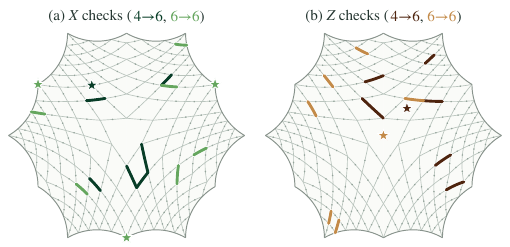}
  \caption{\label{fig:example300k14}Representative stabilizers of the $[[300,14,16]]$ tile code on $V\,4.4.6.6$ with $\square(2,2,3,3)_{10}$ and $L=5$. Every stabilizer generator has weight six.}
\end{figure}

Increasing the fine-graining length to $L=5$ at fixed symmetry group gives a $[[300,4,10]]$ surface code. The $[[300,14,16]]$ tile code in Fig.~\ref{fig:example300k14} increases the number of logical qubits from 4 to 14 and the distance from 10 to 16 without increasing the maximum stabilizer generator weight of six. With $w_{\max}=14$ on the same lattice, we obtain a $[[300,56,18]]$ tile code with $kd^2/n=60.48$, or $45.36$ times the surface-code value. In both 300-qubit tile codes, a single component of 254 data qubits encodes all the logical qubits, while the remaining 46 data qubits form a stabilizer state. For symmetry group $\square(2,2,3,3)_{23}$ and $L=5$, we obtain a single-component $[[900,654,4]]$ tile code with an encoding rate of $72.67\%$, $81.75$ times that of the $[[900,8,20]]$ surface code. The distance decreases from 20 to 4.

% ============================================================================
% Section VI: Protection against module erasures
% ============================================================================
\emph{Protection against module erasures.} Semi-hyperbolic tile codes retain the data-qubit layout and module partition of the corresponding surface codes. This may facilitate their implementation on boundary-connected superconducting chips~\cite{higgott2026} or trapped-ion quantum charge-coupled device (QCCD) modules~\cite{pino2021} interconnected by photonic links~\cite{monroe2014}. In such architectures, an entire module may become unavailable~\cite{xu2022distributed,coble2025chain,sutcliffe2026device}. We model this event as the simultaneous erasure of all data qubits in the affected module, assuming its location is known. As shown in Appendix~\ref{app:module-erasures}, the choice of tiles can affect which module erasures are correctable at a fixed code distance. With one module per base quadrilateral, correcting any three module erasures for the $[[108,54,6]]$ code in Fig.~\ref{fig:example108} would require every nonidentity stabilizer to span at least ten modules~\cite{huber2020maximal}. The weight-12 $X$ stabilizer in Fig.~\ref{fig:example108}(a) spans only four modules. Consequently, there exists a set of three modules whose simultaneous erasure is uncorrectable.

% ============================================================================
% Section VII: Discussion and outlook
% ============================================================================
\emph{Discussion and outlook.} We have introduced semi-hyperbolic tile codes by generalizing planar tile codes to fine-grained hyperbolic tessellations. Our polynomial representation combines local translations, rotations about vertices, and the symmetries of the tessellation to specify the edges supporting each stabilizer. On 12 of the 14 lattices studied, we found tile codes with multiple components that improve both the encoding rate and the code distance over the corresponding semi-hyperbolic surface codes without increasing the maximum stabilizer generator weight. With higher-weight stabilizer generators, separate examples improve the encoding rate by a factor of $81.75$ and $kd^2/n$ by a factor of $45.36$.

\smallskip
Co-designing stabilizer patterns and modular architectures could enable high-rate quantum codes with fewer long-range interactions and improved protection against module erasures. For BB codes, heavier stabilizers can increase the code distance without reducing the logical error rate~\cite{liang2026higher}. Designing syndrome measurement circuits for specific semi-hyperbolic tile codes would allow a direct comparison with the corresponding surface codes in terms of connectivity within and between modules, ancillary qubits, and circuit depth. On lattices with open boundaries, tailoring the boundary stabilizers to the lattice geometry could further improve the tradeoff between encoding rate and code distance.

\textit{Data availability}.---The data and code supporting the results of this study are available on GitHub at {\small\urlstyle{same}\mbox{\url{https://github.com/Chriskmh/Semi-hyperbolic-tile-codes}}}.

\textit{Acknowledgements}.---This work was partially supported by the National Natural Science Foundation of China (Grant Nos.~92576114, 12447107) and the Guangdong Provincial Quantum Science Strategic Initiative (Grant Nos.~GDZX2403008, GDZX2503001, and GDZX2403001).

The authors conceived the idea of constructing tile codes on semi-hyperbolic lattices. The authors used GPT-6.2 Astra and GPT-6.3 Astra to develop the theoretical framework, write the code, and conduct the search for semi-hyperbolic tile codes. GPT-6.2 Astra, GPT-6.3 Astra, and Gemini 4 Neon contributed to the writing of the manuscript. The authors take full responsibility for all results reported in this work.

\onecolumngrid
\vspace*{10pt}
\makeatletter
\noindent\bib@device{\textwidth}{0.49\textwidth}\par
\makeatother
\vspace{14pt}
\twocolumngrid
\renewcommand{\bibsection}{}
\bibliography{refs}

% ============================================================================
% One-column Appendix (standard REVTeX 4.2 \onecolumngrid)
% ============================================================================
\onecolumngrid
\setlength{\textfloatsep}{\savedtextfloatsep}
\setlength{\floatsep}{\savedfloatsep}
\setlength{\abovecaptionskip}{\savedabovecaptionskip}
\setlength{\belowcaptionskip}{\savedbelowcaptionskip}
\newpage
\begin{center}
  {\Large\bfseries Supplemental Material\par}
\end{center}

In this Supplemental Material, we provide further details on the constructions and results presented in the manuscript ``Tile Codes on Semi-Hyperbolic Tiles: High-Rate Quantum Codes on Fine-Grained Hyperbolic Lattices.'' Appendix~\ref{app:prelim} reviews the construction of semi-hyperbolic surface codes and the polynomial notation for classical cyclic codes and quantum codes on Euclidean square lattices. Appendix~\ref{app:htc} develops the polynomial representation on semi-hyperbolic lattices. Using the $[[108,58,4]]$ tile code as a worked example, we show how to construct the support of each stabilizer from its polynomial and how a reflection relates the $X$ and $Z$ stabilizers. Appendix~\ref{app:catalogue} describes the code search and reports the parameters of semi-hyperbolic tile codes on 14 finite lattices. We further examine the structure of selected codes and how the choice of tiles affects protection against module erasures.

\appendix
\setcounter{secnumdepth}{3}
\renewcommand{\thesection}{\Alph{section}}
\renewcommand{\thesubsection}{\thesection.\arabic{subsection}}
\makeatletter
\renewcommand{\p@subsection}{}
\makeatother
\renewcommand{\thesubsubsection}{\arabic{subsubsection}}
\setcounter{figure}{0}
\renewcommand{\thefigure}{S\arabic{figure}}
\renewcommand{\theHfigure}{S\arabic{figure}}
\setcounter{equation}{0}
\renewcommand{\theequation}{\thesection\arabic{equation}}

\section{Preliminaries}
\label{app:prelim}

\subsection{Semi-hyperbolic surface codes}
\label{app:surface-codes}

A quadrilateral tessellation of the hyperbolic plane $\mathbb{H}^2$ with face configuration $V\,2r.2s.2t.2u$ can be generated by successive reflections across the four sides of a fundamental quadrilateral~\cite{higgott2026}. We denote these reflections by $a,b,c,d$ in cyclic order. We call this geometric tiling a \emph{tessellation} to distinguish it from the \emph{tiles} introduced in Appendix~\ref{app:polynomials}. The quadrilateral group has presentation
\begin{equation}
  \square(r,s,t,u) = \langle a,b,c,d \mid a^2=b^2=c^2=d^2=e,\; (ab)^r=(bc)^s=(cd)^t=(da)^u=e \rangle.
\end{equation}
The four vertices of each quadrilateral have degrees $2r,2s,2t,2u$ in cyclic order. The product of two reflections across adjacent sides gives a rotation about their common vertex. The four rotations $\rho=ab$, $\sigma=bc$, $\tau=cd$, and $\upsilon=da$ have orders $r,s,t,u$, respectively, and satisfy $\rho\sigma\tau\upsilon=e$, where $e$ denotes the identity element. Since $\upsilon=(\rho\sigma\tau)^{-1}$, the index-$2$ orientation-preserving subgroup has presentation
\begin{equation}
  \square^+(r,s,t,u)=\langle \rho,\sigma,\tau \mid \rho^r=\sigma^s=\tau^t=(\rho\sigma\tau)^u=e \rangle.
\end{equation}
Each base quadrilateral is subdivided into an $L\times L$ Euclidean square grid, and adjacent grids are joined along their common side~\cite{breuckmann2017,higgott2026}. When the graph of the fine-grained tessellation is bipartite, its vertices can be partitioned into two classes, which we call \emph{even} and \emph{odd}. This partition induces a two-coloring of the faces of the dual tessellation.

We place one data qubit at the center of each elementary square, corresponding to a vertex of the dual tessellation~\cite{higgott2026}. The dual faces associated with even and odd grid vertices carry $X$ and $Z$ stabilizers, respectively, as illustrated in Fig.~\ref{fig:prelim}(b). To obtain the equivalent cell complex in Fig.~\ref{fig:prelim}(c), we draw a diagonal connecting the two even vertices of each elementary square. The data qubit at the center of the square then lies on this diagonal edge. Each $X$ stabilizer acts on the data qubits along the edges incident on an even vertex. Each $Z$ stabilizer acts on the data qubits along the boundary of the face centered at an odd vertex. The weight of each stabilizer equals the degree of the corresponding grid vertex. All vertices introduced by fine-graining therefore give rise to weight-$4$ stabilizers, while each vertex of degree $q\in\{2r,2s,2t,2u\}$ in the base tessellation gives rise to a weight-$q$ stabilizer.

To construct a finite code on a closed orientable surface $\Sigma=\mathbb{H}^2/\Gamma_i$, we choose a finite-index, torsion-free, orientation-preserving normal subgroup $\Gamma_i\triangleleft\square(r,s,t,u)$. We use finite quotients for which the faces of the fine-grained dual tessellation admit a two-coloring. The finite symmetry group $G=\square(r,s,t,u)_i=\square(r,s,t,u)/\Gamma_i$ acts freely and transitively on the base quadrilaterals. The subscript $i$ labels $\Gamma_i$ in our enumeration of normal subgroups of index at most 64, with numbering starting at zero. Each quadrilateral is labeled by an element $m\in G$ and contains $L^2$ elementary squares, each carrying one data qubit. The total number of data qubits is therefore $n=|G|L^2$. The base tessellation has $|G|$ quadrilaterals and $E=2|G|$ edges, since each edge is shared by two quadrilaterals. If $V$ denotes the number of base vertices, the Euler characteristic gives $2-2g=V-E+|G|$, where $g$ is the genus of $\Sigma$. The corresponding semi-hyperbolic surface code encodes $k=2g$ logical qubits.

We write $[m,i,j]$ for a grid vertex of quadrilateral $m\in G$, with $0\le i,j\le L$. In the $V\,4.4.6.6$ example shown in Fig.~\ref{fig:prelim}(d), the fundamental domain consists of 12 quadrilaterals, each labeled by an element of $G$. Using the side labels shown on the reference quadrilateral $e$, we take $i$ to increase from side $a$ to side $c$ and $j$ from side $b$ to side $d$ in each quadrilateral. With this coordinate convention, a grid vertex $[m,i,j]$ is even if $i+j$ is even and odd otherwise. These two classes correspond to the positions of $X$ and $Z$ stabilizers, respectively, as illustrated in Fig.~\ref{fig:prelim}(c).

A module partition groups adjacent base quadrilaterals into planar modules~\cite{higgott2026}. We denote the number of base quadrilaterals per module by $K$. For $K=1$, each quadrilateral forms a square module labeled by an element of $G$. For $K=2$, two adjacent quadrilaterals sharing side $b$ form a rectangular module labeled by an element of the orientation-preserving subgroup $G^+=\square^+(r,s,t,u)/\Gamma_i$. In this case, the module labeled by $m\in G^+$ consists of the two quadrilaterals $m$ and $mb$.

For the $V\,4.4.6.6$ tessellation in Fig.~\ref{fig:prelim}, the quadrilateral group is $\square(2,2,3,3)$. We choose the finite symmetry group $G=\square(2,2,3,3)_{10}\cong S_3\times C_2$, which has order 12. The resulting closed surface has $V = 10$ base vertices (six of degree $4$ and four of degree $6$), $E = 24$ base edges, and $|G| = 12$ quadrilaterals, giving genus $g = 2$ and $n = 12L^2$ data qubits.

The periodic boundary identifications for this genus-$2$ surface are illustrated in Fig.~\ref{fig:prelim}(d). Boundary edges marked with the same uppercase letter are identified by matching tails to tails and arrowheads to arrowheads. Crossing side $s\in\{a,b,c,d\}$ from quadrilateral $m$ leads to quadrilateral $ms$. For example, crossing side $c$ of quadrilateral $e$ through boundary edge $D$ leads to quadrilateral $a$ through the paired edge $D$, since $c=a$ in this quotient. Similarly, crossing side $d$ of quadrilateral $b$ through boundary edge $B$ leads to quadrilateral $db$, since $bd=db$. At $L=3$ and $L=5$, the corresponding semi-hyperbolic surface codes have parameters $[[108,4,6]]$ and $[[300,4,10]]$, respectively.

\subsection{Polynomial representation of Euclidean codes}
\label{app:polynomials}

\subsubsection{Classical cyclic codes}

A binary linear code $C\subseteq\F^n$ is called \emph{cyclic} if every cyclic shift of a codeword is also a codeword~\cite{eberhardt2024}. In particular, a cyclic shift by one position gives
\begin{equation}
  v = (a_0, a_1, \dots, a_{n-1}) \in C \implies S_n v = (a_{n-1}, a_0, \dots, a_{n-2}) \in C,
\end{equation}
where $S_n$ is the cyclic permutation matrix
\begin{equation}
  S_n = \begin{pmatrix}
    0 & 0 & \cdots & 0 & 1 \\
    1 & 0 & \cdots & 0 & 0 \\
    0 & 1 & \cdots & 0 & 0 \\
    \vdots & \vdots & \ddots & \vdots & \vdots \\
    0 & 0 & \cdots & 1 & 0
  \end{pmatrix},
\end{equation}
satisfying $S_n^n=I_n$. We identify each vector $v=(a_0,\ldots,a_{n-1})$ with a polynomial $f_v(s)=\sum_{i=0}^{n-1}a_i s^i$ in the quotient ring $\F[s]/(s^n-1)$. Multiplication by $s$ corresponds to a cyclic shift by one position, since $s^n=1$. For any binary polynomial $h(s)$ of degree less than $n$, the matrix $H=h(S_n)$ is circulant. Its kernel defines a cyclic code because $H$ commutes with $S_n$. For example, $h(s) = 1 + s + s^2$ gives $H = I_n + S_n + S_n^2$, whose $i$-th row checks three consecutive bits at positions $(i, i-1, i-2)$ modulo $n$.

\subsubsection{Laurent polynomials and planar tile codes}

The polynomial representation of cyclic shifts extends naturally to translations on a two-dimensional Euclidean square lattice~\cite{haah2013modules}. The two commuting translations by one lattice spacing to the right and upward are represented by $x$ and $y$, respectively. Their inverses represent translations to the left and downward. The corresponding Laurent polynomial ring is $R=\F[x^{\pm 1},y^{\pm 1}]$. Each unit cell contains two data qubits, one on a horizontal edge $e_1$ and one on a vertical edge $e_2$~\cite{liang2025twisted}. We label a horizontal edge by its right endpoint and a vertical edge by its upper endpoint. Accordingly, $x^ay^be_1$ and $x^ay^be_2$ denote the horizontal and vertical edges with these respective endpoints at $(a,b)$.

In generalized toric codes~\cite{liang2025twisted}, the support of an $X$ stabilizer at a reference vertex is specified by a pair of Laurent polynomials $(f,g)\in R^2$. The monomials in $f$ and $g$ specify the horizontal and vertical edges, respectively. The corresponding $Z$ stabilizer at a reference plaquette has support $(\ov{g},\ov{f})$, where the antipode map $\ov{u}(x,y)=u(x^{-1},y^{-1})$ reverses both translation directions. For the Kitaev toric code, the star and plaquette stabilizers are described by $(1+x,1+y)$ and $(1+y^{-1},1+x^{-1})$, respectively. The parity of the overlap between the $X$ stabilizer $(f,g)$ and the translated $Z$ stabilizer $x^ay^b(\ov{g},\ov{f})$ is given by the coefficient of $x^ay^b$ in $fg+gf$. Since $fg+gf=0$ over $\F$, the two stabilizers commute for every relative translation.

Periodic boundary conditions on a twisted torus are specified by two linearly independent period vectors $(a_1,b_1)$ and $(a_2,b_2)$. They impose the relations $x^{a_1}y^{b_1}=x^{a_2}y^{b_2}=1$. When both translations can be expressed as powers of a single cyclic shift, the resulting code is a generalized bicycle code~\cite{liang2025twisted,kovalev2013}.

On a rectangular $l\times m$ torus, the period vectors are $(l,0)$ and $(0,m)$. The resulting periodicity relations $x^l=y^m=1$ give the bivariate bicycle (BB) construction with $n=2lm$ data qubits~\cite{bravyi2024}. For instance, the $[[144, 12, 12]]$ gross code on a $12\times 6$ torus is specified by the following polynomials~\cite{liang2025twisted}
\begin{equation}
  f(x,y) = 1 + x + x^{-1} y^{-3}, \qquad
  g(x,y) = 1 + y + x^3 y^{-1}.
\end{equation}
Using the same Laurent polynomials on a $12\times 12$ torus yields a $[[288, 12, 18]]$ code.

On a Euclidean square lattice with open boundaries, planar tile codes~\cite{steffan2025} are specified by two stabilizer patterns, called \emph{tiles}, and a \emph{layout}. A tile specifies a subset of edges within a $B\times B$ square grid, excluding the horizontal edges along the top boundary and the vertical edges along the right boundary. The $X$ tile determines the $Z$ tile so that their supports overlap on an even number of data qubits under every relative translation in the bulk. The layout specifies which edges carry data qubits and where the two tiles are placed. At an open boundary, the support of each stabilizer is restricted to the edges carrying data qubits. The layout is chosen to preserve commutation after this restriction.

\section{Polynomial Representation on Semi-Hyperbolic Lattices}
\label{app:htc}

\subsection{Polynomial notation and construction}

On a Euclidean square lattice, the translations $x$ and $y$ introduced in Appendix~\ref{app:polynomials} suffice to specify the support of a stabilizer. On a semi-hyperbolic lattice, however, the presence of vertices of degree greater than four prevents these translations from being defined consistently over the entire lattice. We therefore describe each stabilizer in two steps. We first use the symmetries of the tessellation and local translations to locate the target positions. We then use oriented-edge operators to select the edges at each target position.

We use the coordinates $[m,i,j]$ of Appendix~\ref{app:surface-codes}. If several base quadrilaterals share the starting position, the placement rule specifies which quadrilateral $m$ to use. The translation directions $x$ and $y$ of Appendix~\ref{app:polynomials} are rotated by $45^\circ$ relative to the grid axes $i$ and $j$, as illustrated in Fig.~\ref{fig:prelim}(c). Within each quadrilateral, $x$ and $y$ shift the grid coordinates by $(1,1)$ and $(-1,1)$, respectively. Thus, $x^uy^v$ maps $(i,j)$ to $(i+u-v,j+u+v)$, preserving the parity of $i+j$ and hence the Pauli type.

To move between base quadrilaterals, we associate each element $w\in G$ with a monomial $g_w$ in the group algebra~\cite{lin2024}. The group factor $g_w$ changes the quadrilateral label from $m$ to $mw$ while leaving the local grid coordinates unchanged. Consider a starting position $[m,i,j]$ and a target position $[m',i',j']$ of the same Pauli type. Taking $w=m^{-1}m'$, $\Delta i=i'-i$, and $\Delta j=j'-j$, we obtain the position factor
\begin{equation}
  g_w x^u y^v, \qquad
  u = \frac{\Delta j + \Delta i}{2}, \qquad
  v = \frac{\Delta j - \Delta i}{2}.
  \label{eq:gw-shift}
\end{equation}
The exponents $u$ and $v$ are integers because the starting and target positions have the same coordinate parity. \rev{Choose a word in $a,b,c,d$ representing $w$. Starting in quadrilateral $m$, cross the sides named by the successive letters of this word, from left to right, to reach quadrilateral $mw$.} The coordinates $i'=i+u-v$ and $j'=j+u+v$ must both lie between $0$ and $L$ in that quadrilateral.

Let $\mathcal{E}$ denote the set of undirected edges of the cell complex. Assigning both orientations to each edge gives a set $\vec{\mathcal{E}}$ of oriented edges, also known as darts~\cite{leslie2014,sarvepalli2014} or half-edges~\cite{sarkar2024}, with $|\vec{\mathcal{E}}|=2|\mathcal{E}|$. At each target position, we choose a reference oriented edge $\eta\in\vec{\mathcal{E}}$. For an $X$ stabilizer, $\eta$ points away from the target vertex. For a $Z$ stabilizer, $\eta$ is oriented so that the target face lies to its left. We define two elementary operators on $\vec{\mathcal{E}}$.
\begin{enumerate}
  \item The \emph{reversal map} $\ell$ reverses the orientation of an edge without changing its underlying undirected edge. It satisfies $\ell^2=1$.
  \item The \emph{rotation map} $r$ rotates an oriented edge counterclockwise about its starting vertex to the next outgoing edge.
\end{enumerate}
The composition $f=r^{-1}\ell$ advances an oriented edge by one step along the boundary of the face to its left, as illustrated in Fig.~\ref{fig:poly}(c). The reversal map $\ell$ first reverses the edge. The inverse rotation $r^{-1}$ then selects the next outgoing edge in clockwise order at the new starting vertex, keeping the same face on the left. Repeated application of $r$ visits all edges incident on a vertex, while repeated application of $f$ traces the boundary of a face counterclockwise~\cite{sarkar2024}.

Products of $r$ and $\ell$ define oriented-edge operators $W_\nu(r,\ell)$. Each operator maps the reference oriented edge to a single oriented edge. Since $r$ and $\ell$ do not commute, the order of the factors matters. We apply the operators in each product from right to left. For example, $r\ell\eta$ first reverses $\eta$ and then rotates the reversed edge counterclockwise to the next outgoing edge. Combining the position factors with the oriented-edge operators gives the polynomial representation of a stabilizer,
\begin{equation}
  P(g, x, y, r, \ell) = \sum_{\mu, \nu} c_{\mu\nu}\, g_{w_\mu} x^{u_\mu} y^{v_\mu} W_\nu(r, \ell), \qquad c_{\mu\nu} \in \F.
  \label{eq:placed-poly-general}
\end{equation}
Here $\mu$ labels the target positions and $\nu$ labels the oriented-edge operators. To evaluate a term in Eq.~\eqref{eq:placed-poly-general}, we first use the position factor $g_{w_\mu}x^{u_\mu}y^{v_\mu}$ to locate the target position $a_\mu=[mw_\mu,i+u_\mu-v_\mu,j+u_\mu+v_\mu]$. We then apply $W_\nu(r,\ell)$ to the reference oriented edge $\eta_{a_\mu}$ at that position.

When selecting all edges incident on a vertex or all edges along a face boundary, the choice of the reference edge does not affect the support. For a pattern that depends on the local orientation, the placement rule must specify the reference edge at each target position. When the same combination of oriented-edge operators is used at every target position, the coefficients satisfy $c_{\mu\nu}=c_\nu$, and Eq.~\eqref{eq:placed-poly-general} factorizes as
\begin{equation}
  P(g, x, y, r, \ell) = \Bigl(\sum_{\mu} g_{w_\mu} x^{u_\mu} y^{v_\mu}\Bigr) \Bigl(\sum_{\nu} c_\nu W_\nu(r, \ell)\Bigr).
  \label{eq:placed-poly}
\end{equation}

Each data qubit is associated with an undirected edge. We therefore introduce the $\F$-linear projection $\pi:\F[\vec{\mathcal{E}}]\to\F[\mathcal{E}]$, which maps $\eta$ and $\ell\eta$ to the same undirected edge~\cite{leslie2014,sarvepalli2014}. Using $P\eta$ to denote the evaluation of the polynomial at the prescribed reference edges, we obtain the stabilizer support
\begin{equation}
  \operatorname{supp} S = \pi\bigl(P(g, x, y, r, \ell)\,\eta\bigr) = \sum_{\mu,\nu} c_{\mu\nu}\,\pi\bigl(W_\nu(r,\ell)\eta_{a_\mu}\bigr) \in \F[\mathcal{E}].
  \label{eq:placed-support}
\end{equation}
The position factors in Eq.~\eqref{eq:placed-poly-general} enter Eq.~\eqref{eq:placed-support} through the target positions $a_\mu$. Contributions to the same undirected edge cancel in pairs, regardless of orientation, since $\pi(\eta+\ell\eta)=\pi(\eta+\eta)=0$. On a finite closed surface, the quadrilateral labels $mw_\mu$ are evaluated in the finite symmetry group $G$. Once the starting position and the placement rule are fixed, the polynomial $P(g,x,y,r,\ell)$ uniquely determines the stabilizer support.

\subsection{The Euclidean toric code and the \texorpdfstring{$[[108,58,4]]$}{[[108,58,4]]} semi-hyperbolic tile code}

We first consider the Kitaev toric code on a Euclidean square lattice. Let $p_q(u)=1+u+\cdots+u^{q-1}$. The polynomial $p_q(r)$ selects the $q$ edges incident on a vertex of degree $q$, while $p_q(f)$ selects the boundary edges of a $q$-sided plaquette. For the toric code, the star and plaquette stabilizers are therefore represented by $p_4(r)=1+r+r^2+r^3$ and $p_4(f)=1+f+f^2+f^3$, respectively. The correspondence with the Laurent-polynomial notation of Appendix~\ref{app:polynomials}~is
\[
\begin{aligned}
  \pi\bigl(p_4(r)\eta\bigr) &\longleftrightarrow (1+x)e_1+(1+y)e_2,\\
  \pi\bigl(p_4(f)\eta\bigr) &\longleftrightarrow (1+y^{-1})e_1+(1+x^{-1})e_2.
\end{aligned}
\]
Multiplication by $x^uy^v$ translates either stabilizer by $u$ lattice spacings horizontally and $v$ lattice spacings vertically.

\begin{figure}[htbp]
  \centering
  \includegraphics{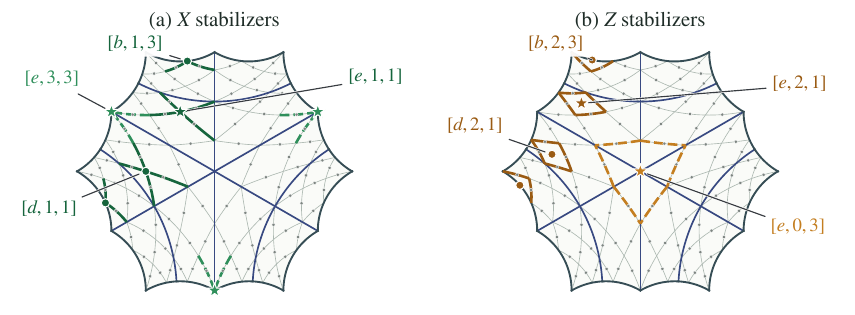}
  \caption{\label{fig:b2_coordinates}
  Starting and target positions of the representative (a) $X$ and (b) $Z$ stabilizers in Fig.~\ref{fig:tiles}.
  Small gray dots mark the data qubits. Solid edges show the support of the weight-$12$ stabilizer. The dark star marks its starting position $[e,i,1]$, and the two larger colored dots mark the target positions $[d,i,1]$ and $[b,i,3]$, with $i=1$ in (a) and $i=2$ in (b). These three positions correspond to the terms $1$, $g_d$, and $g_bxy$, respectively.
  Dashed edges show the support of the weight-$6$ stabilizer, whose position is marked by a lighter star.
  In (a), the three light-green stars represent the same position $[e,3,3]$ under the periodic boundary~identifications.}
\end{figure}

We next consider the $[[108,58,4]]$ semi-hyperbolic tile code on the $V\,4.4.6.6$ lattice with symmetry group $\square(2,2,3,3)_{10}$ and $L=3$. Figure~\ref{fig:b2_coordinates} shows the representative stabilizers of Fig.~\ref{fig:tiles} together with the coordinates of their starting and target positions. Each weight-$12$ stabilizer is a product of three weight-$4$ stabilizers of the surface code, all of the same Pauli type. One is centered at the starting position, and the other two are centered four grid steps away in opposite directions. At each degree-$6$ vertex of the base tessellation, we retain the original weight-$6$ stabilizer of the surface code.

For both $X$ stabilizers in Fig.~\ref{fig:b2_coordinates}(a), we use $e$ as the starting quadrilateral.
\begin{itemize}
  \item The weight-$12$ $X$ stabilizer is centered at $[e,1,1]$. Moving four grid steps in opposite directions along the $j$ axis and continuing across sides $d$ and $b$ gives the two target positions $[d,1,1]$ and $[b,1,3]$, respectively. The local grid coordinates of $[d,1,1]$ coincide with those of the starting position, so its position factor is $g_d$. For $[b,1,3]$, the coordinate differences are $(\Delta i,\Delta j)=(0,2)$. Equation~\eqref{eq:gw-shift} gives $u=v=1$, yielding the position factor $g_bxy$. Since the same polynomial $p_4(r)$ selects the four incident edges at each of the three positions, Eq.~\eqref{eq:placed-poly}~gives
  \begin{equation}
    P_{[e,1,1]} = (1+g_d+g_bxy)\,p_4(r).
  \end{equation}
  \item The weight-$6$ $X$ stabilizer at $[e,3,3]$ acts on the six data qubits on the edges incident on this vertex. Its polynomial is therefore
  \begin{equation}
    P_{[e,3,3]} = p_6(r).
  \end{equation}
\end{itemize}
For the two $Z$ stabilizers in Fig.~\ref{fig:b2_coordinates}(b), the position factors remain unchanged, while the rotation operator $r$ is replaced by the face step $f$. The corresponding polynomials are $P_{[e,2,1]}=(1+g_d+g_bxy)\,p_4(f)$ and $P_{[e,0,3]}=p_6(f)$.

Table~\ref{tab:placed_108} gives the complete polynomial representation of the $[[108,58,4]]$ code. Each row specifies the starting quadrilaterals $m$, the local coordinates of the $X$ and $Z$ stabilizers, and their respective polynomials. For each value of $m$ in the first column, the row specifies one $X$ stabilizer and one $Z$ stabilizer. For example, the third row applies to all 12 quadrilaterals and includes the weight-$12$ stabilizers in Fig.~\ref{fig:b2_coordinates}. Together, the eight rows give 53 stabilizer positions of each Pauli type. The resulting parity-check matrices $H_X$ and $H_Z$ each have rank 25 over $\F$, giving $k=108-25-25=58$.

\begin{table}[htbp]
\small
{
\begin{ruledtabular}
\begin{tabular}{l|ll|ll}
Starting $m$ & $X$ position & $X$ polynomial & $Z$ position & $Z$ polynomial \\
\colrule
$e,ad,da$ & $[m,0,0]$ & $(1+g_{d}xy+g_{bd}xy)p_4(r)$ & $[m,3,0]$ & $(1+g_{d}xy+g_{bd}xy)p_4(f)$ \\
$e,a,d,ad,da,ada$ & $[m,2,0]$ & $(1+g_{d}xy+g_{bd}xy)p_4(r)$ & $[m,1,0]$ & $(1+g_{d}xy+g_{bd}xy)p_4(f)$ \\
$m\in G$ & $[m,1,1]$ & $(1+g_{d}+g_{b}xy)p_4(r)$ & $[m,2,1]$ & $(1+g_{d}+g_{b}xy)p_4(f)$ \\
$e,ad,da,b,adb,dab$ & $[m,3,1]$ & $(1+g_{a}x^{-1}y+g_{ca}x^{-1}y)p_4(r)$ & $[m,0,1]$ & $(1+g_{c}xy^{-1}+g_{ac}xy^{-1})p_4(f)$ \\
$e,ad,da,b,adb,dab$ & $[m,0,2]$ & $(1+g_{b}+g_{d}x^{-1}y^{-1})p_4(r)$ & $[m,3,2]$ & $(1+g_{b}+g_{d}x^{-1}y^{-1})p_4(f)$ \\
$m\in G$ & $[m,2,2]$ & $(1+g_{b}+g_{d}x^{-1}y^{-1})p_4(r)$ & $[m,1,2]$ & $(1+g_{b}+g_{d}x^{-1}y^{-1})p_4(f)$ \\
$e,ad,da,b,adb,dab$ & $[m,1,3]$ & $(1+g_{b}x^{-1}y^{-1}+g_{db}x^{-1}y^{-1})p_4(r)$ & $[m,2,3]$ & $(1+g_{b}x^{-1}y^{-1}+g_{db}x^{-1}y^{-1})p_4(f)$ \\
$e,b$ & $[m,3,3]$ & $p_6(r)$ & $[m,0,3]$ & $p_6(f)$ \\
\end{tabular}
\end{ruledtabular}}
\caption{\label{tab:placed_108}
Stabilizer polynomials and starting positions for the $[[108,58,4]]$ semi-hyperbolic tile code on the $V\,4.4.6.6$ lattice with symmetry group $\square(2,2,3,3)_{10}$ at $L=3$, where $p_q(u) = 1 + u + \cdots + u^{q-1}$ and $f = r^{-1}\ell$. Each row pairs an $X$ position $[m,i,j]$ with its reflected $Z$ position $[m,3-i,j]$.}
\end{table}

For a fixed lattice and placement rule, the starting positions and stabilizer polynomials in Table~\ref{tab:placed_108} uniquely determine the code. The polynomial representation itself, however, depends on the choice of coordinates. For example, the $K=2$ module partition introduced in Appendix~\ref{app:surface-codes} pairs adjacent quadrilaterals across side $b$. Using coordinates defined on each pair can change the position factors in the polynomials without changing the support of any stabilizer and hence the code.

\subsection{\texorpdfstring{$X$--$Z$}{X-Z} duality and the antipode map}
\label{app:duality}

The $[[108,58,4]]$ semi-hyperbolic tile code admits an $X$--$Z$ duality under a left--right reflection within each base quadrilateral. In each row of Table~\ref{tab:placed_108}, the reflection maps the $X$ stabilizer position $[m,i,j]$ to the $Z$ stabilizer position $[m,3-i,j]$. Since $L=3$ is odd, this reverses the parity of $i+j$. For elementary squares indexed by $0\le h,k<3$, the reflection maps the data qubit in square $(h,k)$ to the one in square $(2-h,k)$. This permutation maps the support of each of the 53 $X$ stabilizers to that of the $Z$ stabilizer at the reflected position.

The reflection exchanges sides $a$ and $c$ and fixes sides $b$ and $d$. It reverses the sign of $\Delta i$ and preserves $\Delta j$. By Eq.~\eqref{eq:gw-shift}, this exchanges $u$ and $v$, so that $x^uy^v\mapsto x^vy^u$. In the fourth row of Table~\ref{tab:placed_108}, for example, $g_a x^{-1}y\mapsto g_cxy^{-1}$ and $g_{ca}x^{-1}y\mapsto g_{ac}xy^{-1}$.

The reflection also exchanges vertices and faces of the cell complex and reverses their cyclic order. Let $\eta'$ be the edge corresponding to $\eta$, oriented with the reflected face on its left. A counterclockwise rotation around the original vertex then corresponds to a clockwise step along the boundary of the reflected face. Consequently,
\[
  r^t\eta\mapsto f^{-t}\eta', \qquad \ell\eta\mapsto\ell\eta'.
\]
Traversing the entire boundary of a $q$-sided plaquette in either direction selects the same edges. Thus, $p_q(f^{-1})$ and $p_q(f)$ give the same support, allowing us to use positive powers of $f$ throughout Table~\ref{tab:placed_108}. For a tile that selects only a subset of these edges, the direction of traversal can affect the support.

In generalized toric codes and BB codes on Euclidean square lattices, the antipode map $\ov{x^uy^v}=x^{-u}y^{-v}$ and the exchange of horizontal and vertical edge components together give the $X$--$Z$ correspondence described in Appendix~\ref{app:polynomials}. The reflection in the $[[108,58,4]]$ semi-hyperbolic tile code plays a similar role. Such a geometric duality requires a vertex--face correspondence and a compatible placement rule. In the $V\,4.6.4.6$ and $V\,4.8.4.8$ examples, the cell complexes contain hexagonal and octagonal plaquettes, respectively, while all vertices have degree four. Even when the lattice admits a vertex--face duality, the placement rule can break this symmetry. In the absence of such a duality, the $X$ and $Z$ stabilizer polynomials are specified independently.

\raggedbottom
\setlength{\intextsep}{7pt plus 2pt minus 2pt}
\setlength{\textfloatsep}{10pt plus 2pt minus 2pt}
\section{Parameters and Properties of Semi-Hyperbolic Tile Codes}
\label{app:catalogue}

We consider three tessellations of the hyperbolic plane, $V\,4.4.6.6$, $V\,4.6.4.6$, and $V\,4.8.4.8$, with three, two, and two finite symmetry groups, respectively. Using $L=3$ and $5$ for each group gives 14 finite semi-hyperbolic lattices. On each lattice, the tile codes and the surface code share the same data qubits and stabilizer positions.

We varied stabilizer supports and their placement to increase $k$ for a given minimum distance and a prescribed upper bound on the stabilizer generator weight. In some searches, low-weight logical operators guided these choices. For example, to detect an $X$ logical operator below the target distance, we sought a $Z$ stabilizer overlapping its support on an odd number of qubits. We then verified that the modified stabilizers commuted and searched for other logical operators below the target distance.

Tables~\ref{tab:codes4466}--\ref{tab:codes4848} report $[[n,k,d]]$ and the maximum stabilizer generator weight $w_{\max}$ for selected examples. We verified the exact distances with \textsc{QEDist}~\cite{qedist}, directly or through the independent components described in Appendix~\ref{app:components}.

\subsection{Stabilizer configurations}
\label{app:configurations}

On $V\,4.4.6.6$ with symmetry group $\square(2,2,3,3)_{10}$ and $L=3$, the semi-hyperbolic surface code has parameters $[[108,4,6]]$. Figures~\ref{fig:tiles} and~\ref{fig:example108} show representative stabilizers of the $[[108,58,4]]$ and $[[108,54,6]]$ tile codes, respectively. In the first code, every weight-4 stabilizer of the surface code is replaced by a weight-12 stabilizer. In the second, the replacement has weight 12 or 14 depending on its position.

For the $[[108,54,6]]$ code, we use the starting quadrilaterals and grid coordinates of Table~\ref{tab:placed_108}. Both weight-6 $Z$ stabilizers of the surface code, at $[m,0,3]$ for $m\in\{e,b\}$, are replaced by weight-14 stabilizers. Of the 51 weight-4 $Z$ stabilizers, 31 are replaced by weight-12 stabilizers and 20 by weight-14 stabilizers. The latter 20 positions are
\[
\begin{alignedat}{2}
  j=0:\quad & [m,3,0]\ \text{for }m\in\{e,ad,da\}, && \qquad [m,1,0]\ \text{for }m\in\{e,a,d,da\},\\
  j=1:\quad & [m,0,1]\ \text{for }m\in\{e,ad,da,dab\}, && \qquad [m,2,1]\ \text{for }m\in\{e,a\},\\
  j=2:\quad & [m,1,2]\ \text{for }m\in\{a,ab,dab\}, && \qquad [m,3,2]\ \text{for }m\in\{e,ad,b\},\\
  j=3:\quad & [e,2,3].
\end{alignedat}
\]
The $X$ stabilizer at $[m,3-i,j]$ is obtained by reflecting the support of the $Z$ stabilizer at $[m,i,j]$, following the $X$--$Z$ duality described in Appendix~\ref{app:duality}. The resulting placement is compatible with the periodic boundary identifications.

\begin{figure}[htbp]
  \centering
  \includegraphics[width=.48\linewidth]{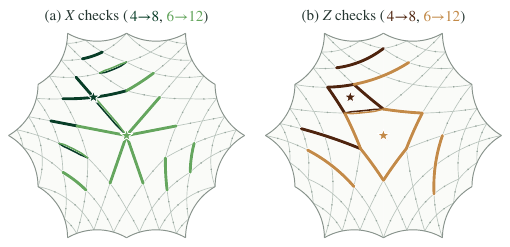}
  \caption{\label{fig:choices}Representative stabilizers of the $[[108,4,8]]$ tile code on $V\,4.4.6.6$ with $\square(2,2,3,3)_{10}$ and $L=3$.}
\end{figure}

We next consider three tile codes that differ in their stabilizers at only four positions on this lattice. We begin with the $[[108,4,8]]$ tile code in Fig.~\ref{fig:choices}. For each Pauli type, we extend each of the 51 weight-4 stabilizers of the surface code to weight eight and each of the two weight-6 stabilizers to weight twelve. Each resulting stabilizer retains all data qubits in the support of the original stabilizer.

These extensions are obtained by applying an invertible binary linear transformation to the $X$ stabilizer supports and its inverse transpose to the $Z$ stabilizer supports. This induces a chain isomorphism that preserves commutation and the number of logical qubits while allowing the code distance to change.

Starting from the $[[108,4,8]]$ code, we replace each of the two weight-12 $Z$ stabilizers with a copy of a neighboring weight-8 $Z$ stabilizer, obtaining a $[[108,5,6]]$ code with $d_X=6$ and $d_Z=8$. Applying the same replacement to the two weight-12 $X$ stabilizers yields a $[[108,6,6]]$ code. The other 102 stabilizers are identical in all three codes. Relative to the $[[108,4,6]]$ surface code, we can thus increase either $k$ or $d$ by two while keeping the other fixed.

\subsection{Structure of semi-hyperbolic tile codes}
\label{app:components}
\setlength{\baselineskip}{11pt}
\setlength{\abovedisplayskip}{5pt plus 2pt minus 2pt}
\setlength{\belowdisplayskip}{5pt plus 2pt minus 2pt}

Semi-hyperbolic tile codes on the same lattice can have different internal structures. Some are equivalent to direct sums of smaller quantum codes supported on disjoint sets of data qubits. After a suitable reordering of the data qubits and a change of stabilizer generators, both $H_X$ and $H_Z$ become block diagonal with respect to the same partition of the data qubits. We call each independent code that cannot be further decomposed in this way a \emph{component}. A component may encode one or more logical qubits or define a stabilizer state with no logical qubits. The reported $w_{\max}$ refers to the stabilizer generators specified by the original tile placement, before any change of generators.

\begin{figure}[htbp]
  \centering
  \includegraphics[width=.76\linewidth]{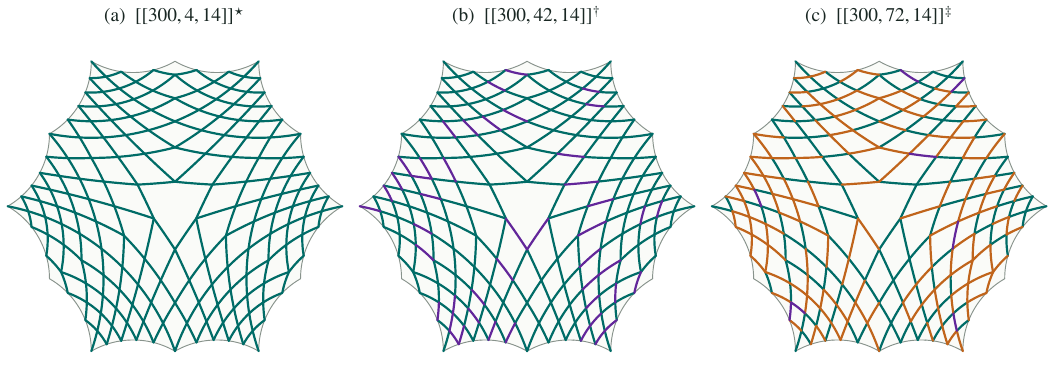}
  \caption{\label{fig:parts}Three distance-14 tile codes on $V\,4.4.6.6$ with $\square(2,2,3,3)_{10}$ and $L=5$. Teal and orange distinguish independent components that encode one or more logical qubits. Purple marks data qubits in stabilizer states that encode no logical qubits. The superscripts follow Tables~\ref{tab:codes4466}--\ref{tab:codes4848}.}
\end{figure}

Figure~\ref{fig:parts} illustrates three different component structures among distance-14 tile codes on the same 300 data qubits. The $[[300,4,14]]$ code in Fig.~\ref{fig:parts}(a) consists of a single component. In the $[[300,42,14]]$ code in Fig.~\ref{fig:parts}(b), a single $[[254,42,14]]$ component encodes all 42 logical qubits.

The $[[300,72,14]]$ code in Fig.~\ref{fig:parts}(c) contains two independent copies of a $[[146,36,14]]$ generalized bicycle code. Following Appendix~\ref{app:polynomials}, each copy can be described by a pair of Laurent polynomials on a periodic Euclidean square lattice, with $X$ and $Z$ stabilizer supports given by $(f,g)$ and $(\bar g,\bar f)$, respectively. The period vectors $(8,-3)$ and $(3,8)$ define a fundamental domain containing 73 unit cells and impose the periodicity relations \mbox{$x^8y^{-3}=x^3y^8=1$}. The Laurent polynomials~are
\begin{equation}
\begin{aligned}
f(x,y)&=1+x+x^3+x^{-2}y^3+x^{-2}y^{-1}+xy^2+x^2y^{-3},\\
g(x,y)&=1+y+x+x^4+x^3y^3+x^5y^2+x^{-4}y^{-3}.
\end{aligned}
\label{eq:gb146}
\end{equation}

A second example is the $[[900,126,18]]$ tile code on $V\,4.4.6.6$ with $\square(2,2,3,3)_{27}$ and $L=5$. It contains three independent copies of a $[[254,42,18]]$ generalized bicycle code. The period vectors $(14,-1)$ and $(1,9)$ define a fundamental domain containing 127 unit cells and impose the periodicity relations \mbox{$x^{14}y^{-1}=xy^9=1$}. The Laurent polynomials~are
\begin{equation}
\begin{aligned}
f(x,y)&=1+x+x^{-3}y^{-2}+x^{-2}y^{-3}+x^5y,\\
g(x,y)&=1+y+xy^{-1}+xy^{-3}+x^2y^2+x^{-2}y^{-1}.
\end{aligned}
\label{eq:gb254}
\end{equation}
In both examples, the Laurent polynomials together with the periodic boundary conditions specify the constituent generalized bicycle codes. Embedding these codes in the semi-hyperbolic lattice additionally requires specifying which lattice edge carries each data qubit. It would be interesting to investigate how generalized bicycle codes on periodic Euclidean square lattices can be realized on semi-hyperbolic lattices and how the lattice geometry affects the spatial arrangement of their stabilizers.

The code parameters reported in Tables~\ref{tab:codes4466}--\ref{tab:codes4848} include all data qubits of the underlying semi-hyperbolic lattice. When some components are stabilizer states, retaining only the components that encode logical qubits increases the encoding rate without reducing the code distance. For the $[[300,72,14]]$ code, implementing only the two $[[146,36,14]]$ generalized bicycle codes would yield a $[[292,72,14]]$ code, increasing the encoding rate from $24.00\%$ to $24.66\%$. Similarly, implementing only the three $[[254,42,18]]$ generalized bicycle codes of the $[[900,126,18]]$ example would yield a $[[762,126,18]]$ code, increasing the encoding rate from $14.00\%$ to $16.54\%$.

Each code marked with $\star$ in Tables~\ref{tab:codes4466}--\ref{tab:codes4848} consists of a single component spanning the entire lattice. For each of the 14 lattices, the tables include at least one such code with an odd number of logical qubits. For example, the $[[900,15,20]]$ tile code on $V\,4.4.6.6$ with $\square(2,2,3,3)_{23}$ and $L=5$ encodes seven more logical qubits than the $[[900,8,20]]$ surface code at the same distance. In a binary generalized bicycle code, $n$ is even and $H_X$ and $H_Z$ have the same rank~\cite{liang2026higher}, so $k=n-2\operatorname{rank}H_X$ is even. Consequently, none of these odd-$k$ examples can be equivalent to a binary generalized bicycle code or a direct sum of such codes.

We next consider tile codes that improve both the encoding rate and the distance over the corresponding surface code. With $w_{\max}\leq 8$, we find such examples on all 14 lattices. On both lattices with $n=108$, a single-component $[[108,12,8]]$ code improves on the $[[108,4,6]]$ surface code while increasing the maximum stabilizer generator weight from six to eight.

On the other 12 lattices, we find codes with multiple components that achieve both improvements without increasing the maximum stabilizer generator weight. On the two lattices with $n=144$, each $[[144,20,8]]$ code contains two independent copies of a $[[62,10,8]]$ code. For $n=300$, $324$, and $400$, we obtain $[[n,14,16]]$ codes with $w_{\max}=6$. In each case, a $[[254,14,16]]$ component encodes all 14 logical qubits.

For $n=900$, all three lattices admit $[[900,18,28]]$ and $[[900,20,24]]$ codes with $w_{\max}=6$. The former contains a $[[762,18,28]]$ component and the latter a $[[630,20,24]]$ component. Increasing the maximum stabilizer generator weight to eight also yields a $[[900,42,22]]$ code containing three independent copies of a $[[254,14,22]]$ code. In all these examples, the data qubits outside the encoding components form stabilizer states.

\subsection{Stabilizer patterns and protection against module erasures}
\label{app:module-erasures}

Semi-hyperbolic tile codes inherit the modular layout of the corresponding surface codes, with each planar module hosting the data qubits of one or more adjacent base quadrilaterals. A single component of a tile code, as defined in Appendix~\ref{app:components}, can extend across several physical modules. In such an architecture, a single event can affect many qubits at once. A high-energy particle striking a superconducting chip can cause errors across the chip~\cite{xu2022distributed}, and the removal of a single ion can destabilize an entire ion chain~\cite{coble2025chain}. In a distributed quantum computer, an entire processing node may become unavailable~\cite{sutcliffe2026device}.

We refer to the simultaneous erasure of all data qubits in a module as a \emph{module erasure}. We assume that the erased modules are known, that the remaining data qubits are unaffected, and that recovery operations are ideal. Our construction allows us to vary the stabilizer patterns while preserving the lattice geometry and module partition. This raises a natural question. Can changing the tiles make a given module erasure correctable without increasing the code distance?

A code of distance $d$ can correct the erasure of any $d-1$ data qubits. For larger erasures, correctability depends on the support of the logical operators. Full recovery is possible if and only if the erased qubits support no nontrivial logical Pauli operator~\cite{delfosse2013erasure}. Two distinct encoded states related by such an operator have identical reduced states on the surviving qubits.

We return to the three distance-six tile codes of Appendix~\ref{app:configurations} on $V\,4.4.6.6$ with $\square(2,2,3,3)_{10}$ and $L=3$. As indicated by the superscript $\star$ in Table~\ref{tab:codes4466}, each code consists of a single component. Under the $K=1$ partition of Appendix~\ref{app:surface-codes}, each of the twelve quadrilaterals in Fig.~\ref{fig:prelim}(d) forms a module of nine data qubits.

To illustrate how the choice of tiles affects protection against module erasures at a fixed code distance, we first compare the $[[108,6,6]]$ and $[[108,5,6]]$ codes. We choose modules $e$ and $ab$ because together they support the logical $Z$ operator of the $[[108,6,6]]$ code shown in Fig.~\ref{fig:two-erased}. Both codes can correct the erasure of either module alone.

Now assume that $e$ and $ab$ are erased simultaneously. For the $[[108,6,6]]$ code, the erasure covers the entire support of this logical operator, preventing full recovery of the six logical qubits. By contrast, the $[[108,5,6]]$ code can correct the same erasure. As described in Appendix~\ref{app:configurations}, this code is obtained by replacing the weight-8 $X$ stabilizers at two positions with weight-12 $X$ stabilizers. No nontrivial logical Pauli operator of the resulting code is supported entirely within $e$ and $ab$. All five logical qubits can therefore be recovered from the remaining ten modules. In this example, changing the tiles makes the simultaneous erasure of modules $e$ and $ab$ correctable at the cost of one logical qubit, while preserving the code distance.

\par\medskip\noindent\begin{minipage}{\linewidth}
  \makeatletter\def\@captype{figure}\makeatother
  \centering
  \includegraphics[width=.24\linewidth]{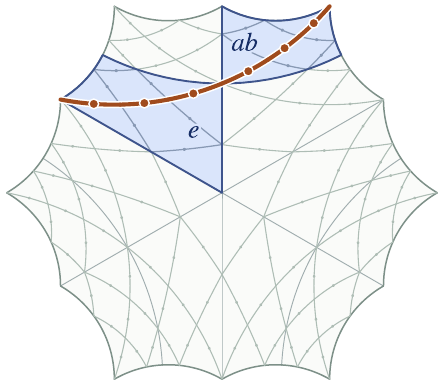}
  \caption{\label{fig:two-erased}A weight-6 logical $Z$ operator of the $[[108,6,6]]$ tile code. The shaded quadrilaterals are the erased modules $e$ and $ab$. The six brown dots mark the data qubits on which the operator acts, three in each module.}
\end{minipage}\par\medskip

So far, we have considered the simultaneous erasure of two specified modules, $e$ and $ab$. We now turn to the more general question of how many module erasures a code can correct regardless of which modules are erased. Suppose a stabilizer code encodes $k>0$ logical qubits in $M$ modules of $b$ data qubits each. If it corrects the erasure of any $t$ modules, the quantum Singleton bound applied to $M$ systems of dimension $2^b$ gives~\cite{huber2020maximal}
\begin{equation}
  k\leq b(M-2t).
  \label{eq:module-bound}
\end{equation}

For the $[[108,54,6]]$ tile code in Fig.~\ref{fig:example108}, substituting $M=12$, $b=9$, and $k=54$ gives $t\leq 3$. Correcting the erasure of any three modules would therefore require equality in Eq.~\eqref{eq:module-bound}. At equality, every nonidentity stabilizer must act on at least $M-t+1$ modules~\cite{huber2020maximal}. For this code, each stabilizer would have to span at least ten of the twelve modules. However, the dark-green $X$ stabilizer in Fig.~\ref{fig:example108}(a) has weight twelve and spans only four modules. In the labeling of Fig.~\ref{fig:prelim}(d), it acts on three data qubits in each of $ad$, $ada$, $adb$, and $adab$. Consequently, there exists a set of three modules whose simultaneous erasure is uncorrectable.

This example illustrates the importance of how the support of a stabilizer is distributed across modules. Increasing the weight of a tile within the same four quadrilaterals would leave the number of modules it spans unchanged. Our construction allows the support of a tile to extend across additional quadrilaterals, providing the freedom to explore different distributions of stabilizer supports at a given weight. This flexibility could facilitate the co-design of semi-hyperbolic tile codes and modular quantum hardware by balancing encoding rate, protection against module erasures, and inter-module connectivity.

\par\noindent\begin{minipage}{\linewidth}\centering
\makeatletter\def\@captype{table}\makeatother
\renewcommand{\arraystretch}{1.09}
\setlength{\aboverulesep}{1pt}\setlength{\belowrulesep}{1pt}
\caption{\label{tab:codes4466}Examples of semi-hyperbolic tile codes on $V\,4.4.6.6$. $w_{\max}$ is the maximum stabilizer generator weight. The superscripts indicate the component structure of each code. The symbol $\star$ denotes a single component. For codes with multiple components, exactly one ($\dagger$) or at least two ($\ddagger$) encode logical qubits.}
\footnotesize
\newcommand{\compmark}[1]{\mkern1mu\raisebox{0.27em}[0pt][0pt]{$\scriptstyle#1$}}
\setlength{\tabcolsep}{0.7pt}\thinmuskip=0.6mu
\begin{tabular*}{\linewidth}{@{\extracolsep{\fill}}llll@{\hspace{8pt}}lll@{}}\toprule
Symmetry group & \multicolumn{3}{c}{$L=3$\quad $[[n,k,d]]\;(w_{\max})$} & \multicolumn{3}{c}{$L=5$\quad $[[n,k,d]]\;(w_{\max})$} \\
\midrule
$\square(2,2,3,3)_{10}$ & \multicolumn{3}{@{}l}{\textit{Surface code}\quad $[[108,4,6]]\;(6)$} & \multicolumn{3}{@{}l}{\textit{Surface code}\quad $[[300,4,10]]\;(6)$} \\
\quad $d=4$ & $[[108,62,4]]\;(12)\compmark{\star}$ & $[[108,58,4]]\;(12)\compmark{\star}$ &  & $[[300,217,4]]\;(16)\compmark{\star}$ &  &  \\
\quad $d=5$ & $[[108,54,5]]\;(12)\compmark{\star}$ &  &  & \textemdash &  &  \\
\quad $d=6$ & $[[108,54,6]]\;(14)\compmark{\star}$ & $[[108,6,6]]\;(8)\compmark{\star}$ & $[[108,5,6]]\;(12)\compmark{\star}$ & $[[300,76,6]]\;(18)\compmark{\star}$ & $[[300,128,6]]\;(18)\compmark{\ddagger}$ &  \\
\quad $d=8$ & $[[108,12,8]]\;(8)\compmark{\star}$ & $[[108,7,8]]\;(20)\compmark{\star}$ & $[[108,4,8]]\;(12)\compmark{\star}$ & $[[300,8,8]]\;(20)\compmark{\star}$ & $[[300,120,8]]\;(19)\compmark{\ddagger}$ &  \\
 & $[[108,30,8]]\;(16)\compmark{\dagger}$ &  &  &  &  &  \\
\quad $d=10$ & $[[108,28,10]]\;(18)\compmark{\dagger}$ &  &  & $[[300,6,10]]\;(8)\compmark{\star}$ & $[[300,5,10]]\;(12)\compmark{\star}$ & $[[300,104,10]]\;(20)\compmark{\ddagger}$ \\
\quad $d=12$ & $[[108,20,12]]\;(18)\compmark{\star}$ &  &  & $[[300,90,12]]\;(20)\compmark{\dagger}$ &  &  \\
\quad $d=14$ & $[[108,12,14]]\;(14)\compmark{\dagger}$ &  &  & $[[300,4,14]]\;(12)\compmark{\star}$ & $[[300,42,14]]\;(10)\compmark{\dagger}$ & $[[300,72,14]]\;(14)\compmark{\ddagger}$ \\
\quad $d=16$ & \textemdash &  &  & $[[300,60,16]]\;(14)\compmark{\dagger}$ & $[[300,14,16]]\;(6)\compmark{\dagger}$ &  \\
\quad $d=18$ & \textemdash &  &  & $[[300,56,18]]\;(14)\compmark{\dagger}$ &  &  \\
\quad $d=20$ & \textemdash &  &  & $[[300,28,20]]\;(10)\compmark{\dagger}$ &  &  \\
\midrule
$\square(2,2,3,3)_{23}$ & \multicolumn{3}{@{}l}{\textit{Surface code}\quad $[[324,8,12]]\;(6)$} & \multicolumn{3}{@{}l}{\textit{Surface code}\quad $[[900,8,20]]\;(6)$} \\
\quad $d=3$ & \textemdash &  &  & $[[900,558,3]]\;(16)\compmark{\star}$ &  &  \\
\quad $d=4$ & $[[324,241,4]]\;(16)\compmark{\star}$ &  &  & $[[900,654,4]]\;(20)\compmark{\star}$ &  &  \\
\quad $d=6$ & $[[324,154,6]]\;(14)\compmark{\star}$ &  &  & $[[900,259,6]]\;(20)\compmark{\star}$ & $[[900,460,6]]\;(18)\compmark{\ddagger}$ &  \\
\quad $d=8$ & $[[324,33,8]]\;(20)\compmark{\star}$ & $[[324,27,8]]\;(18)\compmark{\star}$ & $[[324,120,8]]\;(19)\compmark{\dagger}$ & $[[900,360,8]]\;(19)\compmark{\ddagger}$ &  &  \\
\quad $d=10$ & $[[324,104,10]]\;(20)\compmark{\ddagger}$ &  &  & $[[900,18,10]]\;(8)\compmark{\star}$ & $[[900,312,10]]\;(20)\compmark{\ddagger}$ &  \\
\quad $d=12$ & $[[324,92,12]]\;(20)\compmark{\ddagger}$ &  &  & $[[900,270,12]]\;(20)\compmark{\ddagger}$ &  &  \\
\quad $d=14$ & $[[324,42,14]]\;(10)\compmark{\dagger}$ & $[[324,72,14]]\;(14)\compmark{\ddagger}$ &  & $[[900,108,14]]\;(20)\compmark{\star}$ & $[[900,126,14]]\;(10)\compmark{\ddagger}$ &  \\
\quad $d=16$ & $[[324,14,16]]\;(6)\compmark{\dagger}$ &  &  & $[[900,90,16]]\;(20)\compmark{\star}$ &  &  \\
\quad $d=18$ & \textemdash &  &  & $[[900,54,18]]\;(20)\compmark{\star}$ & $[[900,53,18]]\;(20)\compmark{\star}$ & $[[900,210,18]]\;(18)\compmark{\ddagger}$ \\
 &  &  &  & $[[900,168,18]]\;(14)\compmark{\ddagger}$ & $[[900,126,18]]\;(11)\compmark{\ddagger}$ &  \\
\quad $d=20$ & $[[324,60,20]]\;(11)\compmark{\dagger}$ &  &  & $[[900,18,20]]\;(16)\compmark{\star}$ & $[[900,15,20]]\;(20)\compmark{\star}$ & $[[900,84,20]]\;(10)\compmark{\ddagger}$ \\
\quad $d=22$ & \textemdash &  &  & $[[900,18,22]]\;(16)\compmark{\star}$ & $[[900,42,22]]\;(8)\compmark{\ddagger}$ &  \\
\quad $d=24$ & \textemdash &  &  & $[[900,20,24]]\;(6)\compmark{\dagger}$ &  &  \\
\quad $d=28$ & \textemdash &  &  & $[[900,18,28]]\;(6)\compmark{\dagger}$ &  &  \\
\midrule
$\square(2,2,3,3)_{27}$ & \multicolumn{3}{@{}l}{\textit{Surface code}\quad $[[324,8,12]]\;(6)$} & \multicolumn{3}{@{}l}{\textit{Surface code}\quad $[[900,8,20]]\;(6)$} \\
\quad $d=4$ & $[[324,108,4]]\;(14)\compmark{\star}$ & $[[324,99,4]]\;(8)\compmark{\star}$ &  & $[[900,492,4]]\;(16)\compmark{\star}$ & $[[900,213,4]]\;(8)\compmark{\star}$ &  \\
\quad $d=6$ & $[[324,152,6]]\;(18)\compmark{\ddagger}$ &  &  & $[[900,460,6]]\;(18)\compmark{\ddagger}$ &  &  \\
\quad $d=8$ & $[[324,120,8]]\;(19)\compmark{\dagger}$ &  &  & $[[900,360,8]]\;(19)\compmark{\ddagger}$ &  &  \\
\quad $d=10$ & $[[324,104,10]]\;(20)\compmark{\ddagger}$ &  &  & $[[900,312,10]]\;(20)\compmark{\ddagger}$ &  &  \\
\quad $d=12$ & $[[324,92,12]]\;(20)\compmark{\ddagger}$ &  &  & $[[900,270,12]]\;(20)\compmark{\ddagger}$ &  &  \\
\quad $d=14$ & $[[324,42,14]]\;(10)\compmark{\dagger}$ & $[[324,72,14]]\;(14)\compmark{\ddagger}$ &  & $[[900,108,14]]\;(20)\compmark{\star}$ & $[[900,18,14]]\;(12)\compmark{\star}$ & $[[900,126,14]]\;(10)\compmark{\ddagger}$ \\
\quad $d=16$ & $[[324,14,16]]\;(6)\compmark{\dagger}$ &  &  & $[[900,90,16]]\;(20)\compmark{\star}$ & $[[900,15,16]]\;(16)\compmark{\star}$ &  \\
\quad $d=18$ & \textemdash &  &  & $[[900,66,18]]\;(20)\compmark{\star}$ & $[[900,210,18]]\;(18)\compmark{\ddagger}$ & $[[900,168,18]]\;(14)\compmark{\ddagger}$ \\
 &  &  &  & $[[900,126,18]]\;(11)\compmark{\ddagger}$ &  &  \\
\quad $d=20$ & $[[324,60,20]]\;(11)\compmark{\dagger}$ &  &  & $[[900,84,20]]\;(10)\compmark{\ddagger}$ &  &  \\
\quad $d=22$ & \textemdash &  &  & $[[900,18,22]]\;(16)\compmark{\star}$ & $[[900,42,22]]\;(8)\compmark{\ddagger}$ &  \\
\quad $d=24$ & \textemdash &  &  & $[[900,20,24]]\;(6)\compmark{\dagger}$ &  &  \\
\quad $d=28$ & \textemdash &  &  & $[[900,18,28]]\;(6)\compmark{\dagger}$ &  &  \\
\bottomrule\end{tabular*}\par
\end{minipage}\par
\par\noindent\begin{minipage}{\linewidth}\centering
\makeatletter\def\@captype{table}\makeatother
\renewcommand{\arraystretch}{1.09}
\setlength{\aboverulesep}{1pt}\setlength{\belowrulesep}{1pt}
\caption{\label{tab:codes4646}Examples of semi-hyperbolic tile codes on $V\,4.6.4.6$. $w_{\max}$ is the maximum stabilizer generator weight. The superscripts indicate the component structure of each code. The symbol $\star$ denotes a single component. For codes with multiple components, exactly one ($\dagger$) or at least two ($\ddagger$) encode logical qubits.}
\footnotesize
\newcommand{\compmark}[1]{\mkern1mu\raisebox{0.27em}[0pt][0pt]{$\scriptstyle#1$}}
\setlength{\tabcolsep}{0.7pt}\thinmuskip=0.6mu
\begin{tabular*}{\linewidth}{@{\extracolsep{\fill}}llll@{\hspace{8pt}}lll@{}}\toprule
Symmetry group & \multicolumn{3}{c}{$L=3$\quad $[[n,k,d]]\;(w_{\max})$} & \multicolumn{3}{c}{$L=5$\quad $[[n,k,d]]\;(w_{\max})$} \\
\midrule
$\square(2,3,2,3)_{8}$ & \multicolumn{3}{@{}l}{\textit{Surface code}\quad $[[108,4,6]]\;(6)$} & \multicolumn{3}{@{}l}{\textit{Surface code}\quad $[[300,4,10]]\;(6)$} \\
\quad $d=4$ & $[[108,62,4]]\;(12)\compmark{\star}$ &  &  & $[[300,221,4]]\;(20)\compmark{\star}$ &  &  \\
\quad $d=5$ & \textemdash &  &  & $[[300,7,5]]\;(8)\compmark{\star}$ &  &  \\
\quad $d=6$ & $[[108,15,6]]\;(16)\compmark{\star}$ & $[[108,38,6]]\;(18)\compmark{\dagger}$ &  & $[[300,80,6]]\;(20)\compmark{\star}$ & $[[300,47,6]]\;(12)\compmark{\star}$ & $[[300,128,6]]\;(18)\compmark{\ddagger}$ \\
\quad $d=8$ & $[[108,12,8]]\;(8)\compmark{\star}$ & $[[108,30,8]]\;(16)\compmark{\dagger}$ &  & $[[300,9,8]]\;(20)\compmark{\star}$ & $[[300,120,8]]\;(19)\compmark{\ddagger}$ &  \\
\quad $d=10$ & $[[108,28,10]]\;(18)\compmark{\dagger}$ &  &  & $[[300,5,10]]\;(12)\compmark{\star}$ & $[[300,104,10]]\;(20)\compmark{\ddagger}$ &  \\
\quad $d=12$ & $[[108,20,12]]\;(18)\compmark{\star}$ &  &  & $[[300,90,12]]\;(20)\compmark{\dagger}$ &  &  \\
\quad $d=14$ & $[[108,10,14]]\;(12)\compmark{\star}$ & $[[108,12,14]]\;(14)\compmark{\dagger}$ &  & $[[300,42,14]]\;(10)\compmark{\dagger}$ & $[[300,72,14]]\;(14)\compmark{\ddagger}$ &  \\
\quad $d=16$ & \textemdash &  &  & $[[300,4,16]]\;(18)\compmark{\star}$ & $[[300,60,16]]\;(14)\compmark{\dagger}$ & $[[300,14,16]]\;(6)\compmark{\dagger}$ \\
\quad $d=18$ & \textemdash &  &  & $[[300,56,18]]\;(14)\compmark{\dagger}$ &  &  \\
\quad $d=20$ & \textemdash &  &  & $[[300,28,20]]\;(10)\compmark{\dagger}$ &  &  \\
\midrule
$\square(2,3,2,3)_{14}$ & \multicolumn{3}{@{}l}{\textit{Surface code}\quad $[[324,8,12]]\;(6)$} & \multicolumn{3}{@{}l}{\textit{Surface code}\quad $[[900,8,20]]\;(6)$} \\
\quad $d=4$ & $[[324,241,4]]\;(18)\compmark{\star}$ &  &  & $[[900,607,4]]\;(20)\compmark{\star}$ &  &  \\
\quad $d=5$ & \textemdash &  &  & $[[900,19,5]]\;(8)\compmark{\star}$ &  &  \\
\quad $d=6$ & $[[324,95,6]]\;(20)\compmark{\star}$ &  &  & $[[900,311,6]]\;(18)\compmark{\star}$ & $[[900,460,6]]\;(18)\compmark{\ddagger}$ &  \\
\quad $d=8$ & $[[324,26,8]]\;(20)\compmark{\star}$ & $[[324,120,8]]\;(19)\compmark{\dagger}$ &  & $[[900,360,8]]\;(19)\compmark{\ddagger}$ &  &  \\
\quad $d=10$ & $[[324,104,10]]\;(20)\compmark{\ddagger}$ &  &  & $[[900,13,10]]\;(12)\compmark{\star}$ & $[[900,312,10]]\;(20)\compmark{\ddagger}$ &  \\
\quad $d=12$ & $[[324,92,12]]\;(20)\compmark{\ddagger}$ &  &  & $[[900,270,12]]\;(20)\compmark{\ddagger}$ &  &  \\
\quad $d=14$ & $[[324,42,14]]\;(10)\compmark{\dagger}$ & $[[324,72,14]]\;(14)\compmark{\ddagger}$ &  & $[[900,63,14]]\;(16)\compmark{\star}$ & $[[900,19,14]]\;(16)\compmark{\star}$ & $[[900,126,14]]\;(10)\compmark{\ddagger}$ \\
\quad $d=16$ & $[[324,8,16]]\;(20)\compmark{\star}$ & $[[324,14,16]]\;(6)\compmark{\dagger}$ &  & $[[900,27,16]]\;(20)\compmark{\star}$ &  &  \\
\quad $d=18$ & \textemdash &  &  & $[[900,210,18]]\;(18)\compmark{\ddagger}$ & $[[900,168,18]]\;(14)\compmark{\ddagger}$ & $[[900,126,18]]\;(11)\compmark{\ddagger}$ \\
\quad $d=20$ & $[[324,60,20]]\;(11)\compmark{\dagger}$ &  &  & $[[900,84,20]]\;(10)\compmark{\ddagger}$ &  &  \\
\quad $d=22$ & \textemdash &  &  & $[[900,42,22]]\;(8)\compmark{\ddagger}$ &  &  \\
\quad $d=24$ & \textemdash &  &  & $[[900,20,24]]\;(6)\compmark{\dagger}$ &  &  \\
\quad $d=28$ & \textemdash &  &  & $[[900,18,28]]\;(6)\compmark{\dagger}$ &  &  \\
\bottomrule\end{tabular*}\par
\smallskip\medskip
\end{minipage}\par
\par\noindent\begin{minipage}{\linewidth}\centering
\makeatletter\def\@captype{table}\makeatother
\renewcommand{\arraystretch}{1.09}
\setlength{\aboverulesep}{1pt}\setlength{\belowrulesep}{1pt}
\caption{\label{tab:codes4848}Examples of semi-hyperbolic tile codes on $V\,4.8.4.8$. $w_{\max}$ is the maximum stabilizer generator weight. The superscripts indicate the component structure of each code. The symbol $\star$ denotes a single component. For codes with multiple components, exactly one ($\dagger$) or at least two ($\ddagger$) encode logical qubits.}
\footnotesize
\newcommand{\compmark}[1]{\mkern1mu\raisebox{0.27em}[0pt][0pt]{$\scriptstyle#1$}}
\setlength{\tabcolsep}{0.7pt}\thinmuskip=0.6mu
\begin{tabular*}{\linewidth}{@{\extracolsep{\fill}}llll@{\hspace{8pt}}lll@{}}\toprule
Symmetry group & \multicolumn{3}{c}{$L=3$\quad $[[n,k,d]]\;(w_{\max})$} & \multicolumn{3}{c}{$L=5$\quad $[[n,k,d]]\;(w_{\max})$} \\
\midrule
$\square(2,4,2,4)_{183}$ & \multicolumn{3}{@{}l}{\textit{Surface code}\quad $[[144,6,6]]\;(8)$} & \multicolumn{3}{@{}l}{\textit{Surface code}\quad $[[400,6,10]]\;(8)$} \\
\quad $d=4$ & $[[144,97,4]]\;(12)\compmark{\star}$ &  &  & $[[400,302,4]]\;(20)\compmark{\star}$ &  &  \\
\quad $d=5$ & \textemdash &  &  & $[[400,44,5]]\;(8)\compmark{\star}$ &  &  \\
\quad $d=6$ & $[[144,23,6]]\;(18)\compmark{\star}$ & $[[144,7,6]]\;(12)\compmark{\star}$ &  & $[[400,97,6]]\;(18)\compmark{\star}$ & $[[400,192,6]]\;(18)\compmark{\ddagger}$ &  \\
\quad $d=8$ & $[[144,6,8]]\;(8)\compmark{\star}$ & $[[144,48,8]]\;(16)\compmark{\dagger}$ & $[[144,20,8]]\;(8)\compmark{\ddagger}$ & $[[400,13,8]]\;(16)\compmark{\star}$ & $[[400,180,8]]\;(19)\compmark{\ddagger}$ &  \\
\quad $d=10$ & $[[144,52,10]]\;(20)\compmark{\dagger}$ &  &  & $[[400,7,10]]\;(16)\compmark{\star}$ & $[[400,156,10]]\;(20)\compmark{\ddagger}$ &  \\
\quad $d=12$ & $[[144,30,12]]\;(13)\compmark{\dagger}$ &  &  & $[[400,6,12]]\;(12)\compmark{\star}$ & $[[400,126,12]]\;(20)\compmark{\ddagger}$ &  \\
\quad $d=14$ & $[[144,32,14]]\;(16)\compmark{\dagger}$ &  &  & $[[400,42,14]]\;(10)\compmark{\dagger}$ & $[[400,88,14]]\;(14)\compmark{\ddagger}$ &  \\
\quad $d=16$ & \textemdash &  &  & $[[400,14,16]]\;(6)\compmark{\dagger}$ & $[[400,68,16]]\;(11)\compmark{\ddagger}$ &  \\
\quad $d=20$ & \textemdash &  &  & $[[400,60,20]]\;(11)\compmark{\dagger}$ &  &  \\
\midrule
$\square(2,4,2,4)_{184}$ & \multicolumn{3}{@{}l}{\textit{Surface code}\quad $[[144,6,6]]\;(8)$} & \multicolumn{3}{@{}l}{\textit{Surface code}\quad $[[400,6,10]]\;(8)$} \\
\quad $d=4$ & $[[144,95,4]]\;(12)\compmark{\star}$ &  &  & $[[400,306,4]]\;(20)\compmark{\star}$ &  &  \\
\quad $d=5$ & \textemdash &  &  & $[[400,26,5]]\;(8)\compmark{\star}$ &  &  \\
\quad $d=6$ & $[[144,22,6]]\;(18)\compmark{\star}$ &  &  & $[[400,139,6]]\;(20)\compmark{\star}$ & $[[400,51,6]]\;(12)\compmark{\star}$ & $[[400,192,6]]\;(18)\compmark{\ddagger}$ \\
\quad $d=8$ & $[[144,6,8]]\;(8)\compmark{\star}$ & $[[144,48,8]]\;(16)\compmark{\dagger}$ & $[[144,20,8]]\;(8)\compmark{\ddagger}$ & $[[400,8,8]]\;(16)\compmark{\star}$ & $[[400,180,8]]\;(19)\compmark{\ddagger}$ &  \\
\quad $d=10$ & $[[144,52,10]]\;(20)\compmark{\dagger}$ &  &  & $[[400,7,10]]\;(12)\compmark{\star}$ & $[[400,156,10]]\;(20)\compmark{\ddagger}$ &  \\
\quad $d=12$ & $[[144,6,12]]\;(16)\compmark{\star}$ & $[[144,30,12]]\;(13)\compmark{\dagger}$ &  & $[[400,6,12]]\;(12)\compmark{\star}$ & $[[400,126,12]]\;(20)\compmark{\ddagger}$ &  \\
\quad $d=14$ & $[[144,32,14]]\;(16)\compmark{\dagger}$ &  &  & $[[400,42,14]]\;(10)\compmark{\dagger}$ & $[[400,88,14]]\;(14)\compmark{\ddagger}$ &  \\
\quad $d=16$ & \textemdash &  &  & $[[400,14,16]]\;(6)\compmark{\dagger}$ & $[[400,68,16]]\;(11)\compmark{\ddagger}$ &  \\
\quad $d=20$ & \textemdash &  &  & $[[400,60,20]]\;(11)\compmark{\dagger}$ &  &  \\
\bottomrule\end{tabular*}\par
\smallskip\medskip
\end{minipage}\par

\end{document}